\documentclass[a4paper,11pt]{article}
\usepackage{amsmath}
\usepackage{adjustbox}
\title{ Fermions from Only Orientable Diffeoemorphism Symmetry   }
\author{H.B. Nielsen\footnote{Speaker at the  Work Shop
    ``What comes beyond the Standard Models'' in Bled.}, Niels Bohr Institut,
}
\date{``Bled''   , July , 2026}

\begin{document}

  \maketitle
  \begin{abstract}
    We seek to modify Astri Kleppe's and mine derivation of ``locality''
    from diffeomorphism symmetry and Taylor-expandability by restricting
    the group of diffeomorphisms
    to only those diffeomorphisms, which preserve the orientation of the
    manifold on which they act. To get through to achieve also with this weaker
    assumption the ``locality'' we need to introduce some fields with formally
    anticommuting multiplication, and thus claim that in a theory without
    yet quantum mechanics we have a call for fermions. We only calculate
    properly though
    in the case of a product of three fields - or better field-densities -
    on a $d=1$ dimensional circle.
  \end{abstract}

  BLEJSKE DELAVNICE IZ FIZIKE, LETNIK 27, ŠT. 1\\
BLED WORKSHOPS
IN
PHYSICS
VOL . 27, NO . 1

Proceedings to the 27th Workshop
``What Comes Beyond the
Standard Models''
Bled, July 6–15, 2026 
  
  \section{Introduction}

  In the Random Dynamics project\cite{RD}, on which I have worked for many
  years,
  one takes up various laws of nature and seek, if they  can be derived as
  almost unavoidable consequencies of some other laws of nature, hoping at the
  very speculative end, that we can derive everythig known to be almost
  unavoidable. An example of such a derivation from one law of nature, in the
  example the invariance under reparametrization (= diffeomorphism symmetry),
  of another one, roughly called ``locality'', will be reviewed
  below\cite{Astril}.
  The main new content of the present article, then is to present an idea about
  how fermion fields (or particles) can be imagined to come into the picture.
  What I here refer to as ``locality'' is actually that the action of the theory
  has the form given below in equation (\ref{usual}). That the action is of
  this form is a very important ingredient in showing that what happens at
  one point in space does not immendiately influence what happens at a
  different point in space; so calling it ``locallity'' is not completely
  wrong.

  To tell the truth the derivation of this form of the action as an
  integral over all space-time of a local combination of fields effectively
  also used an assumption of Taylor expandability of the a priori
  non-local action, whcih was then imposed the diffeomorphism symmetry.
  In our old work we did not yet discuss the possibility of fermion fields,
  and since fermion fields violate one of the principles/laws needed for
  obtaining locality in the sense of no direct influence over a distance,
  there is a need for discussing seperately the problem of fermions.

  Actually the main point of the present article is to present an in our
  opinion very interesting idea of even predicting the existence of fermions
  from a slightly modified version of the assumption of diffeomorphism
  symmetry, namely that there is only diffeomorphism symmetry under
  diffeomorphisms, that preserve the orientation of the manifold of space-time.

  To get an idea about why it is likely that the appearance of fermions in the
  theory is connected with the derivation of locality, it might be good to have
  in mind, that in quantum field theory in axiomatic approach it is an important
  assumption that for events $x\hbox{ and } y\in {\bf R}^4$ being relatively
  space-like (i.e. in some frame simultaneous) commute
  \begin{eqnarray}
    [\phi(x), \phi(y)] &=&0\\
    \hbox{Well to accept fermions allow } \{\psi(x), \psi(y)\}&=& 0
    \hbox{ instead}; 
    \end{eqnarray}
  here $\phi$ stands for possibly many different bosonic fields and
  $\psi$ for many possibly different fermionic fields.

  This allusion to quantum field theory is only to have in the back of
  the mind for the reader, because our idea below is actually - remarkably
  enough - to obtain a derivation of fermions or rather anti-commuting field
  {\bf already at the classical
    level}!

  In the following section \ref{review} we shall review our old derivation of
  the form (\ref{usual}) of the action effectively
  (but only effectively, because the real result is only the form (\ref{eq1}))
  from the diffeomorphism
  symmetry and an assumption of Taylor expandability as a functional  of the
  true
  a priori non-local action. In section \ref{remarks} we give some remarks
  such as, that our derivation can be considered both quantum mechanically and
  classically, and that a priori just having fermions formally endangers
  locality, because the fermion fields do not commute with other fermion fields
  at space like distances. Then in section \ref{idea} we begin on the
  idea of the present article of considering a model, that is only assumed
  diffeomorphism invariant under orientation preserving diffeomorphisms.
  Unfortunately it mainly becomes  ideas without at least a general
  derivation of the need for anticommuting (classical) fields as we hope in
  the long run to derive. However, in section \ref{restart} we show our point
  for a rather special case, a product of three fields or better field
  densities in a circle one-dimensional manifold/space-time.
  It might be most pedagogical to get the main idea to go directly
  to this section \ref{restart} to see the only example we can provide so far.
  In section \ref{conclusion} we conclude and revue our work.
  
  \section{Review of ``locality'' Derivation with Astri Kleppe}
  \label{review}
  {\bf Astri and I claim: We derive locality (weak form) from
    Diffeomorphism Symmetry}\cite{Astril} and Taylor-expandability of the
  fundamental action.

  When we impose the action to be diffeomorphism invariant and
  ``analytical as a
  functional'', the action must be of the form
  \begin{eqnarray}
    S[\phi] &=& F(\int {\bf L}_1(x)d^4x, \int {\bf L}_2(x)d^4x, ...,
    \int {\bf L}_N(x)d^4x)\label{eq1}
  \end{eqnarray}
  where the integrals over space time $\int {\bf L}_i(x)d^4x$ are of the usual
  type for diffeomorphism invaraint theory actions, an intergral over a
  (Lagrange) density
  ${\bf L}_i(x)$ (transforming as if with the $\sqrt{g}$ factor).  While $S$ is
  of course a functional of the very generally
  denoted fields $\phi(x)$, the $F$ on the right hand side is just a
  {\bf function} of all the possible integrals of the type
  $\int {\bf L}_i(x)d^4x$, which can be formed. 

    Even an action of the form (\ref{eq1}) is not truly local. Actually one
    usually in physics, in quantum field theory say, assumes that the action
    is rather of the form (\ref{usual}) slightly below or if you as we here
    did denote various Lagrangian densities with the assumed
    reparametrization symmetry(= diffeomorphism symmetry) as
    ${\bf L}_i(x)$, we can say that 
    {\bf Usual Locality means the Action of the form:}
  \begin{eqnarray}
    S[\phi]_{usual} &=& \int \Sigma_i a_i {\bf L}_i(x) d^4x \label{usual} 
  \end{eqnarray}
  with the $a_i$ being constant coefficients.

  But we can check that our derived form
   \begin{eqnarray}
    S[\phi] &=& F(\int {\bf L}_1(x)d^4x, \int {\bf L}_2(x)d^4x, ...,
    \int {\bf L}_N(x)d^4x)
   \end{eqnarray}
   is {\bf almost} good enough in practice.

   Indeed the 
  {\bf most Imortant Reason, that Our form is Sufficient is:}

  The equation of motion from our form (\ref{eq1}) gets
  \begin{eqnarray}
  0&=& \delta S[\phi]\\
  &=& \Sigma_i \frac{\partial F(\int {\bf L_1}(x)d^4x,...)}
  {\partial \int {\bf L}_i(x)d^4x} *\delta \int {\bf L}_i(x)d^4x\\
  &=&  \delta \int \Sigma_i a_i {\bf L}_i(x) d^4x\\
  &=& \delta S[\phi]_{usual}
  \end{eqnarray}
provided we can take
\begin{eqnarray}
  a_i &=&  \frac{\partial F(\int {\bf L_1}(x)d^4x,...)}
  {\partial \int {\bf L}_i(x)d^4x}.
\end{eqnarray}

  {\bf Both $a_i$ and  $\frac{\partial F(\int {\bf L_1}(x)d^4x,...)}
    {\partial \int {\bf L}_i(x)d^4x}$ independent of space and time.}

  But fundamentally  does $\frac{\partial F(\int {\bf L_1}(x)d^4x,...)}
  {\partial \int {\bf L}_i(x)d^4x}$ depend on what goes on in the
  whole Universe both in the past the present and the future.

  The $a_i$ 's are the coupling constants or mass etc. parameters in the
  action. Now as a prediction of our model deriving ``locality'' we obtain
  some expressions for these coupling constant or action parameters, but
  since we do not know the a priori non-local action behind we cannot
  without helping assumptions get anything out of these formulas for the
  coupling constants. We anyway have to determine the coupling constants
  etc. just by fitting them to experimental data. It should however be
  mentioned, that in our picture it would be so surprising if the coupling
  constants etc. e.g. the cosmological constant would be fine tuned in a
  way that requires knowledge of the future. Have in mind that the cosmological
  constant suposedly had the same value even in early times, when the
  temperature was so high that there had never before existed a piece of vacuum
  so cleaned from material that its energy density were not completely over
  shadowed when we think of accuracies of todays vacuum energies as measured.
  That is to say, at the early time there had not since big bang (or whatever
  start) yet existed any place sufficiently clean for the fine tuning
  of vacuum energy to day being of any relvance. So the cosmological constant
  must have been precognant!\cite{Brioni} This sort of precognance of the
  coupling constants
  is in our picuture more acceptable than in a naive thinking of the future
  not being known.

  Our model can also be speculated to lead to that the coupling constants
  will take on critical values, so that it could be a model behind our
  principle ``multiple criticallity point principle''\cite{MPP}.

  \subsection{How did the form (\ref{eq1}) come about?}
  It may be needed to mention, even if only very intuitively and crudely,
  how we derived the form of the action (\ref{eq1}) for an action obeying
  diffeomorphism symmetry:

  E. g. two points on the space-time manifold can relative to each other in a
  diffeomorphism invariant way  only
  be either the same point or different. There is no distance so the only
  invariant information on different points is that they are different.

  Our tecnique was to Taylor expand the action functional considering the
  values of all the fields in all the manifold points as the variables on which
  the action functional depends, and thus imagine a Taylor expansion of a
  function of infinitely many variables. The summation over these many variables
  become integrals, and because there is no distingtions between points, but
  if they are identical or not, these integrals become integrals over all
  space-time. Further these integrals must be so that they are performed
  over quantities, which under reparametrization transform as densities
  (i.e. like scalars times a $\sqrt{g}$ or a quantity transforming like
  a $\sqrt{g}$, where $g$ is the determinant of the metric tensor.).
  Thus the whole action ends up having to be of the form of a function
  (not a functional) of such diffeomorphism invariant integrals over densities.
  But that is our resulting form (\ref{eq1}).

\section{Remarks}
\label{remarks}

  {\bf We did not commit ourselves as to whether the action we deduced to be
    ``practically local'' was to be used classically or quantum mechanically.}

  We only deduced that the diffeomorphism symmerty was sufficient for deriving
  this ``practical locality''.

  {\bf Idea of locality: small spatial systems develop in time approximately
    independently.}
  \begin{figure}
  \includegraphics{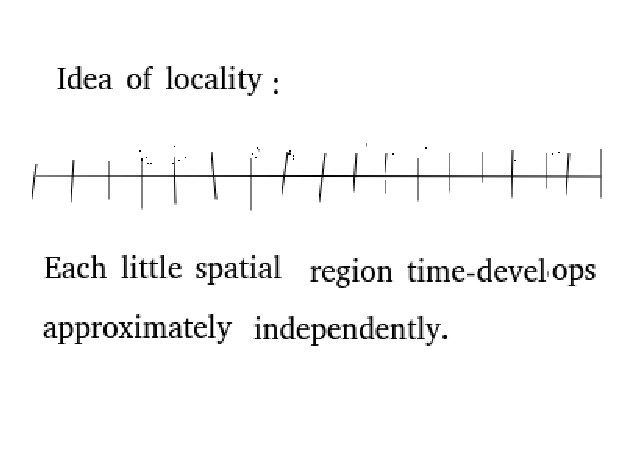}
  \caption{The horizontal line symbolizes the three dimensional space and
    the small intervals between the vertical line-pieces are small pieces
    of space, on which under locality the fields will develop inependently
    until there has been time for a signal less fast than light-speed to
    provide the influence. It is of course to ensure this locality needed
    that the local Hamiltonian density at a point $\vec{x}$ only depends on
    the fields infinitesimally near to $\vec{x}$. Since the Hamiltonian density
    gets derived from the Lagrangian density, it is clear that the
    form (\ref{usual}) is needed for locality.}
\end{figure}
  {\bf Content of locality (quanticaly):}

  \begin{itemize}
  \item Hamiltonian roughly sum over the contribtuions to the small
    space-pieces:
    \begin{eqnarray}
      H &=& \int {\bf \cal H}(x) d^3x
    \end{eqnarray}
  \item The degrees of freedom at different space-regions must be independent,
    i.e. commute.
    
    \end{itemize}
  
  {\bf The Locality in formulas:}

  At a moment of time ($t$-value) \hbox{[with relativity a spacelike surface]}
  
  \begin{eqnarray}
    \hbox{Hamiltonian } H &=& \int {\bf \cal H}(\phi(\vec{x}, t))d^3\vec{x}\\
    \hbox{with } {\bf \cal H}(\phi(\vec{x},t))&=&
    \hbox{``hamiltonian density''}\nonumber\\
    \lbrack \phi(\vec{x},t), \phi(\vec{y},t)\rbrack &=& 0 (\hbox{for }
    \vec{x} \ne
    \vec{y}). 
    \end{eqnarray}


  {\bf A priori Fermions look not local (David Fairlie):}

  Just replacing $\lbrack \phi(\vec{x},t), \phi(\vec{y},t)\rbrack =0$ by
  $\{ \phi(\vec{x},t), \phi(\vec{y},t)\} =0$ sound a priori {\bf not} leading
  to locality.

  If we take the hamiltonian density to always have an even number of fermion
  field factors, we might consider infintesimally close products of fermion
  fields a kind of boson fields and use them instead of the true fermion fields.
  Then we could claim locality after all even with the fermions.

  This rule of an even number of fermion factors in each term can be considered
  a consequence of roational invariance under rotations by an angle $2\pi$

  \section{Our Idea}
  \label{idea}
  \subsection{Our Point}
  
  {\bf Main Idea of Present Talk:}

    {\bf Only assuming diffeoemorphism symmetry under {\huge orientation
        preserving diffeomorphisms} would allow {\huge fermions} }.

    The argument of Astri and mine will not fully work, if we do not have
    symmetry under all
    diffeomorphisms of the mainifold, but only under the orientation preserving
    ones.
    
    \subsection{Orientation preserving Diffeomorphisms}

    Thinking of the diffeomorphisms as bijective maps $x'(x)$ from the
    manifold $M$ considered onto itself the orientation preservation
    means that the restriction of this bijective map to any (small) neighborhood
    has a partial derivative matrix with positive determinant,
    \begin{eqnarray}
      det
      \begin{bmatrix}\frac{\partial x^{'1}}{\partial x^1} &
        \frac{\partial
          x^{'1}}{\partial x^2} & \cdots &\frac{\partial x^{'1}}{\partial x^d}\\
          \frac{\partial x^{'2}}{\partial x^1}&
          \frac{\partial x^{'2}}{\partial x^2}&\cdots&
          \frac{\partial x^{'2}}{\partial x^d}\\
          \cdots&\cdots&\cdots& \cdots\\
          \frac{\partial x^{'d}}{\partial x^1}&
          \frac{\partial x^{'d}}{\partial x^2}& \cdots&
          \frac{\partial x^{'d}}{\partial x^d}
      \end{bmatrix}
      &>&0
    \end{eqnarray}
    where $d$ is the dimensionality of the manifold.

    We would have liked to be able to characterize that a diffeomorphism
    is orientation preserving by specifying how some ordered set of points
    is mapped, but except for dimension $d=1$ this is not possible using
    alone points. One has in fact to use in addition curves and surfaces
    of higher and higher dimensions the higher dimension of the manifold one
    wants
    to consider diffeomorphisms on.

\begin{figure}
    \includegraphics[scale=0.9]{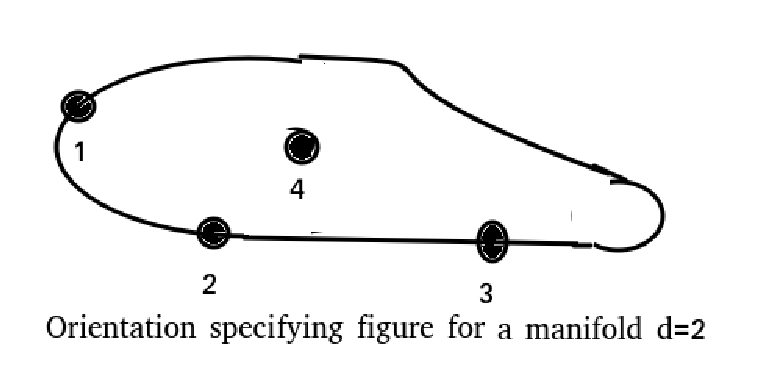}
    \caption{\label{fig2} {\bf Specification of Orientation of
        Two-dimensional Manifold}
      Here the construction of four points and a
      topologically
      counted circle through the three of them. By considering the image of
      this figure under a diffeomorphism one can judge whther it is
      orientation preserving or not. This is for a $d=2$ dimensional
    manifold.}
\end{figure}

    As an example we mention that to specify if a diffeomorphism of a two
    dimensional manifold is orientation preserving we do not just have to
    look at the mapping of an ordered set of two + 2 = 4 points, but must also
    include the mapping of a closed curve (topologically a circle) passing
    through the three of the points. See figure \ref{fig2}.

    But by looking at the image under a diffeomorphism of such a figure with
    a topological circle with three point and the fourth point (not on the
    topological circle)(figure \ref{fig2}) we can by the image under the
    diffeomorphism see if
    it were orientation preserving or not. If it is orientation preserving
    a fourth point inside the topological circle would go again after the
    mapping inside, while for an orientation flipping diffeomorphism
    it would be mapped outside. (We here thought on a manifold topologically
    like an infinite plane so that inside a circle made sense,)
    
 
  {\bf How to specify orientation in $d$ dimensions?}
  You need to specify an orientation:
  
  \begin{itemize}
  \item An ordered set of $d+2$ points on the manifold.
  \item A $d-1$ dimensional closed suface passing through $d+1$ of the
    points.
  \item Imbedded in the latter a $d-2$ dimensional closed surface passing
    through $d$ of the points already mentioned as being on the $d-1$
    dimensional surface.
  \item Contnuing with surfaces of lower and lower dimensions, down to
    one-dimesional curve.
    
  \end{itemize}

  The idea should be that such a combination of surfaces through some of the
  ordered set of $d+2$ points would not be able to go into itself by an
  anti-orientable diffeomorphism. 
  \begin{frame}
    We see that the specification by means of points and surfaces of various
    dimensions of an orientation of a manifold may be a bit complicated, and we
    shall although we believe our idea for getting fermions out should work
    in higher dimensions in the present article keep to $d=1$ and thus
    just illustrate the idea.

    We should also remark, that one may figure out that the ordering of the
    points is important. The orientation specified by the system of sufaces
    just suggested is namely seen to be shifted to the opposite, if one
    makes an odd permutation of the $d+2$ points in the orientation
    specification. This point, that the orientation described is inverted
    by odd permutations of the $d+2$ points is crucial for our idea of
    ``making'' fermions. We shall namely identify the order of such
    an ordered set of $d+2$ points with the writting order of fields
    defined at these points. (But let us return to that below.).
    
\subsection{Again Review of Locality Derivation}
    
  {\bf Intuition behind our derivation of locality:}

  Modulo diffeomorphisms, apart from some points being infinitesimally
  close, all {\bf points are indistinguishable}. So a diffeomorphism invariant
  integral must be constructed from {\bf integrals over the whole manifold}
  of (products of) groups of infinitesimally cloth points.

  The integrals from which to construct the invariant expression
  (the action) should be of course themselves diffeomorphism invariant. 
  
  
  {\bf But if we only have diffeomorphism invariance under orientation
    preserving diffeomorphisms, then some construction from an ordered set
    of $d+2$ points
    cannot be brought
    into each other.}

  By ``constructions'' we here think about ordered sets of $d+2$ points
  with an associated system of surfaces as we talked about earlier to
  specify an orientation.(E.g. figure \ref{fig2} for $d=2$).

  Such a construction - an ordered set of $d+2$ points - can now have
  {\bf two different orientations}

  And the constructions of different orientations will only be related
  by non-orientation preserving diffeomorphisms..
  
  \subsection{Restriction to Dimension $d=1$ of the Manifold.}
  
  {\bf The easiest example is the $d= 1$ dimensional manifold (cricle).}

  An ordered  set $1+2 =3$ points is needed to specify an orientation;
  and {\bf no extra sufaces} are needed for dimension $d=1$.

  \begin{figure}
\includegraphics[scale=0.8]{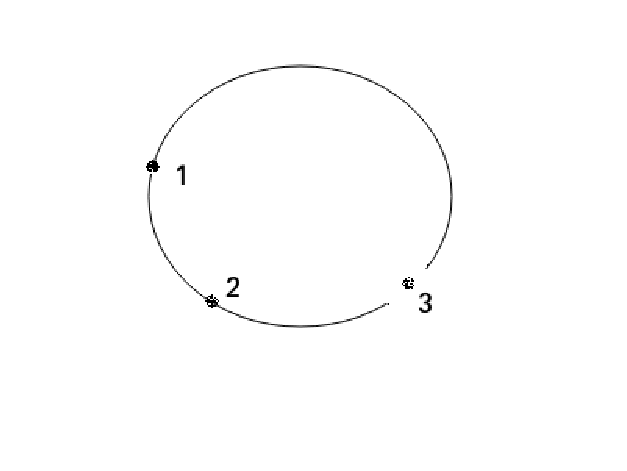}
    \caption{\label{fig3} An ordered set of three point 1, 2, 3 on
      the $d=1$ circle specifies an orientation. On this figure they specify
    the orientation {\em against the clock}. If we make an odd permutation
    of the three points, they would come to specify the orientation
    {\em with the clock}.}
    \end{figure}
  \end{frame}

  {\bf Some integrals must appear in say action as a whole:}

  E.g. a product of three fields $A(x)$, $B(y)$ and $C(z)$ (really it is
  easiest to take
  them to be scalar densities so that an integral as $\int A(x) d^1x $ becomes
  diffeomorphism invariant.), can except for
  infinitesimally close $x$-values only occur in the action through the integral
  \begin{eqnarray}
    I&=&\int\int \int A(x)B(y)C(z)d^1xd^1yd^1z
  \end{eqnarray}
      {\bf in the full diffeomorphism case.}
      
      {\bf But in the case of {\huge only}  diffeomorphism symmetry under
        the {\huge orientation preserving}  diffeomorphisms, a less extended
        integral could be enough.}

      In only orientation preserving diffeomorphism symmetry case the action
      could contain the contribtuions from the two different orientations
      in different ways (with say different coefficients):

      \begin{eqnarray}
        I_{orientation \; xyz \; pos.}&=& \int_{orientation \; xyz \; pos}
        A(x)B(y)C(z)d^1xd^1yd^1z\nonumber\\
        I_{orientation \; xyz \; neg.}&=& \int_{orientation \; xyz \; neg.}
        A(x)B(y)C(z) d^1xd^1yd^1z.\nonumber
        \end{eqnarray}
      If we have such seperate contributions from the different orderings
      of the points $x, \; y, \;and  \; z$ , where the factors
      $A,\;  B, \; and \;   C$ are defined,
      then we cannot come through to show, that the action must be of the form
      (\ref{eq1}) as was the main step in our derivation of ``locality''.
      This derivation needs that we have diffeomorphism symmetry for all
      diffeomorphisms, whatever their orientation preserving or not properties.

      So the trick now is to define some formal fields, which are
      symmetrized or antisymmetrized under some diffeomorphism(s), that does not
      preserve the orientation. The idea is then, that we can obtain
      symmetrized formal fields such that we can only using the orientation
      preserving diffeomorphisms as true symmetries get effectively symmetry
      under all diffeomorphisms, also the orientation non-preserving ones.
      But to keep all the information in the fields, we also need to have
      the antisymmetric combinations of the original fields. That is to
      say, we need formal fields defined as antisymmetric combinations
      of the original fields, antisymmetrized under some orientation
      non-preserving diffeomorphism(s). The reader should have in mind, that
      the orientation preserving diffeomorphisms form a subgroup of the
      group of all diffeomorphisms, such that the group generated by just one
      orientation non-preserving diffeomorphism together with the
      orientation preserving ones becomes the group of all the diffeomorphisms.

      We shall also have in mind, that the original field in the theory
      can be written trivially as the sum of a symmetrized field and an
      antisymmetrized one. So all products of the original fields
      to be used in a Taylor expansion of the action say, can be written
      in terms of the symmetrized and antisymmetrized fields, which we imagine
      to have defined.

      In principle we just choose an arbitrary mirror (but it might
      to come through with the argumentation, which we do
      not quite come in this article, be more clever to choose a 
      different mirror reflection for different cases) reflection map
      (one of the orientation non-preseving diffeomorphisms) $m$.
      (We here assume that the manifold has a simple topology - it is
      orientable and e.g. a $d$-sphere or of topology like
      ${\bf R}^d$-.) The mirror reflection $m$ should have square unity:
      \begin{eqnarray}. 
        m : M & \rightarrow & M\\
        \hbox{denoting the image of } x\in M & by & m(x)\in M\\
        \hbox{We assume } m^2 &=& ``identity'' 
      \end{eqnarray}
      and then define for a field $A(x)$ say,
      \begin{eqnarray}
        \hbox{ symmetrized part } A_s(x) &=& \frac{1}{2} (A(x) + A(m(x)))\\
        \hbox{antisymmetrized part} A_a(x) &=& \frac{1}{2} (A(x)-A(m(x)).
        \end{eqnarray}
      If you use the symmetrized fields $A_s(x)$ and products of them the
      knowledge of there being  symmetry under the orientation preserving
      diffeomorphism
      transformations is enough to argue that an integral over the full
      space of all orders of the points at which the $A_s$'s are taken
      can represent the integral over a restricted region reached by the
      orientation preserving diffeomorphism form a starting configuration.
      So now if we could at first throw away
      the antisymmetric combinations as $A_a(x)$ we could derive the form
      (\ref{eq1}) and get the ``locality'' as in the old work.

      If we keep to products of even numbers of the antisymmetrized fields
      we can also write the allowed integrals of such even number of
      anti-symmetrized fields as integrals over the whole space-time
      (the whole manifold). Even products like $A_a(x)B_a(x)$ will namely
      be so that the non-orientation preserving diffeomorphisms bring
      nothing new.

      The products with an odd number of factors  will cause problems and
      the integrals
      over them over the full manifold will give zero.
      But we wnat them to {\em represent } integrals over a region allowed
      by the symmetry only under the orientation preserving diffeomorphisms,
      so we better obtain some expression propotional to the under only
      orienttion preserving symmetry allowed integral.
      
      \subsection{Discussion for the case of a Circle $d=1$}
      The problem w.r.t. to derive the formula (\ref{eq1}), for which we are
      going, with only having diffeomorphism symmetry under the orientation
      preserving diffeomorphisms, is that we then have the possibility of
      constructing an integral of an (ordered) set of $p$ points, which is
      invariant under the orientation  preserving diffeomorphisms, but
      which is not a full integral integrating each of the $p$ points
      over the full space time manifold. Indeed in a one-dimensional
      (topological circle) manifold, taken as the only example, we shall
      mannage in this article, the orientation preserving diffeomorphisms
      symmetry
      only enforce, that we should have the integral over the positions on the
      circle of the $p$ points lying so that they have a specific cyclic
      ordering on the circle. For instance the integral of a product of
      $p$ fields $A_1(x_1) A_2(x_2) \cdots A_p(x_p)$ over the region enforced
      by {\bf only the orientation preserving diffeomorphisms} would be of the
      form
      \begin{eqnarray}
        \int\cdot\int_{x_1,x_2,...,x_p \hbox{in the cyclic order}}A_1(x_1)A_2(x_2)\cdots
        A_p(x_p) dx_dx_2\cdots dx_p. \label{restricted}
      \end{eqnarray}
      Here the integral only runs over, what we denoted as
      ${x_1,x_2,...,x_p \hbox{in the cyclic order}}$ meaning that
      the points lie in their number order around the circle.
      The region of the cyclic order being fixed
      ${x_1,x_2,...,x_p \hbox{in the cyclic order}}$ only makes up the fraction
      $\frac{p}{p!}$ of the total $p$th cartesian power of the space time
      manifold (in our example the circle) to the $p$th Cartesian power
      $(S^1)^p$. We thus a priori formally
      did not get the form in the old work (\ref{eq1}). However, if the fields
      in the integrand were not the $A_1(x_1) $ etc but the {\bf symmetrized}
      fields $A_{s1}(x_1)$ etc. then these fields would take the same
      values, if some of the arguments $x_1, x_2, ...x_p$ were replaced by the
      their mirror points $m(x_1), m(x_2), ..., m(x_p)$. Then we could argue,
      that we would  include in the needed integral all the possible
      configuarations and thus get rid of the restriction on the integral i.e.
      get rid of the 
      ${x_1,x_2,...,x_p \hbox{in the cyclic order}}$-symbol in the index.

      But even if we did use in this way the symmetrized fields $A_{si}$,
      there would still be more information in the fundamental field, namely
      the antisymmetrized parts $A_{ai}$ and we could still not exclude
      that there could occur in the action an integral over a product of
      $A_{ai}$ fields only integrated over the region of the cyclic
      ordering ${x_1,x_2,...,x_p \hbox{in the cyclic order}}$.

      To come through with getting the ``locality'' derivation form
      (\ref{eq1}), we would have to also somehow extend the definiton of the
      integrand for these antisymmetric fields. We would not get the restricted
      integral just repeated for the other orderings of the $p$ points
      as we did for the symmetrized fields, but rather the added regions to
      the restricted integral would because of the minus sign cancel the
      restricted integral. But we want in order to reach the locality-like
      formula
      to rewrite the restricted integral into a form that would match the
      locality formula (\ref{eq1}).

      The idea, which we suggest now is to remember, that just permuting
      the arguments for the fields can be used to extend the restricted
      integral to the whole unrestricted integral needed for the ``locality''.

      If we use the anti-symmetrized fields in the integrand we get a
      priori the regions, we want to add to the restricted integration region,
      in in such a way, that they cancel the restricted region integral,
      which we should somehow rewrite.

      Now the further idea is to put in an extra sign, when we
      permute the anti-symmetrized fields in a product in order to
      compensate for the signs comming from the defintion of the
      anti-symmetrized parts.

      By adding terms, in which we have permuted the points (somehow) we can
      include regions of integration, which we would otherwise miss. The
      imprtant
      thing is that we permute the arguments $x_1, X_2,...,x_p$ say, because
      those arguments are what get  restricted to smaller region of integration,
      if we have only required diffeomorphism symmetry under the
      orientation preserving diffeomorphisms. We shall choose to think of
      permuting the factors in a product of fields depending on these arguments
      relatively to the order in which they are written as the product. Note
      that in this way we sneak in a significance of the order of writting,
      which for the usual number products we started with is not relevant
      because of commutativity of multiplication.

      In this way we were able to include the integrals that were restricted
      to only certain ordering of the arguments, and thus unpleasant for our
      ``locality''-derivation by extending them to formally full - and thus
      o.k. for ``locality'' - integrals.







  
  \section{Using just Permutation, Repeating argument}
\label{restart}
  {\bf We here give an argument avoiding directly the $A_{s}$ and $A_a$
    but rather only using the permutations}
  \begin{figure}
    \includegraphics{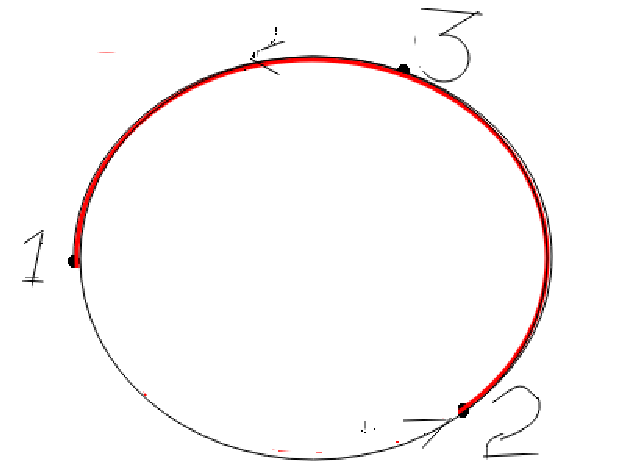}
    \caption{This figure shall illustrate, that if we have only diffeomorphism
      symmetry under orientation preserving diffeomorphisms, there is only a
      symmetry connecting one configuration of three points on the circle
      to another configuration, provided the points lie in the same (cyclic)
      order around the circle. This means that starting from cyclic positively
      ordered set of three points we can with the orientation preserving
      diffeomorphism only get them mapped into a set, which is again cyclically
      positively ordered. This means that if point 1 an point 2 of the set
      comes into the two points marked 1 and 2 on the figure, then the third
      point 3 must necessarily come into the thickly drawn piece of the circle
      (the red piece). It is our main concern in the discussion how to make
      a trick to formally also get it possible to get 3 on the thin
      part of the circle (the black part).}
    \end{figure}
  
  Having in mind the example of $d=1$ the problem with the only orientation
  preserving diffeomorphisms is that the group is not acting 3-transitively -
  i.e. you cannot find always  an orientation preserving diffeomophism
  of the circle bijectively onto itself bringing three given (oredered)
  points into three specified (oredered) points -. The orientation preserving
  diffeomorphisms namely keep the cyclic order of the set of points it maps.

  On a cirle you can define a concept of a cyclic ordering of three or more
  ordered points, by their order relative to an orientation of the circle.

  Really it is our hope to by means of adding surfaces of various dimensions
  as sketched above we could also get characterized the orientation preserving
  diffeomorphisms by their inability of bringing an ordered set of $d+2$ points
  into an odd-ly permuted order. But for higher dimensions than $d=1$ this
  would require much more complicated restrictions than for $d=1$ because of
  these surfaces, and we shall in this article stay with only $d=1$, where
  orientable preserving diffeomorphisms are simply characterized by keeping
  the cyclic order of an ordered set of $d+2 =3$ points.

  In this light we see that we could effectively include the orientation
  non-preserving diffeomorphisms by adding an odd permutation of the
  considered three $d+2=3$ points. allowing to conbine the orientation
  preserving diffeomorphism with a permutation of the three points we would
  effectively get all - also the orientation non-preserving ones -
  diffeomorphisms. And thereby we could get any ordered set of three points
  mapped into any ordered set of three points wanted.

  If we decide to include for some product of fields at three points also
  the product taken at the odd-ly permuted set of points on the manifold,
  we get an integral over the three points (independently) running through
  the whole manifold/circle. This would be an integral of the type, we would
  like to get to the form (\ref{eq1}), which we got with full diffeomorphism
  symmetry in the old work, and which is good for deriving ``locality''.
  However, with only symmetry under the orientation preserving diffeomorphims,
  we have no guarantee that the action could not depend upon the integral over
  the combinations only, where the three ordered points lie in the same
  cyclic order on the the circle. So we must arrange to get this restricted
  integral over points in the specific cyclic order as a function of the
  integrals we can construct and which are of the over-all the manifold
  type.

  \subsection{The Trick}

  The trick to obtain the possibility to construct formal integrals looking like
  the ones in our old work (\ref{eq1}) in spite of that we first get one
  only being an integral over the combination of the three points being at
  cyclically order positions, is to make two extensions to the
  ``anti-cyclic'' ordered
  region, and make these two extensions have opposite sign, so that we can just
  cancel them out by a simple addition. In other words we need to have
  a way of bringing the integral (like (\ref{restricted})) 
   \begin{eqnarray}
        \int\cdot\int_{x_1,x_2,x_3 \hbox{in the cyclic order}}A_1(x_1)A_2(x_2)
        A_3(x_3) dx_dx_2dx_3. \label{restict3}
   \end{eqnarray}
   into a combination of expressions of the form of the integrals in
   (\ref{eq1}) which are integrated over the whole space time to the
   third power.

   We may think of our trick as just adding to the integrand
   $A_1(x_1)A_2(x_2)A_3(x_3)$ a permuted term with both
   plus and minus sign in front:
   \begin{eqnarray}
     A_1(x_1)A_2(x_2)A_3(x_3)&\rightarrow &\\
     \rightarrow A_1(x_1)A_2(x_2)A_3(x_3)
     &+& 1/2*A_1(x_2)A_2(x_1)A_3(x_3)-1/2*A_1(x_2)A_2(x_1)A_3(x_3)\nonumber
     \end{eqnarray}
   which is exactly the same. We here permuted the arguments $x_1$ and $x_2$
   relative to the writting order, so that if we use this writting order
   just whether the thre points $x_1$, $x_2$, and $x_3$ are in cyclic
   or anticyclic order, we got that switched. But if the important
   ordering is the ordering of the {\em arguments} compared to the
   {\em writting order}, it does not matter if we should choose to also
   permute the types of fields $A_1$, $A_2$, and $A_3$ (so as to follow their
   arguments, say) provided we still just trivially have added zero.
   We shall indeed choose to use the trivial addition of zero to give
   \begin{eqnarray}
     A_1(x_1)A_2(x_2)A_3(x_3)&\rightarrow &\\
     \rightarrow A_1(x_1)A_2(x_2)A_3(x_3)
     &+& 1/2*A_2(x_2)A_1(x_1)A_3(x_3)-1/2*A_2(x_2)A_1(x_1)A_3(x_3)\nonumber
     \end{eqnarray}

   But now we can rewrite (\ref{restrict3})
   as
   \begin{eqnarray}
     \int\cdot\int_{x_1,x_2,x_3 \hbox{in the cyclic order}}A_1(x_1)A_2(x_2)
     A_3(x_3) dx_1dx_2dx_3&=&\nonumber\\
     =1/2 * \int\cdot\int \left(A_1(x_1)A_2(x_2)
     A_3(x_3) \right)_{with A_1(x_1) \leftrightarrow A_2(x_2)\; for \, anticyclic}
     dx_1dx_2dx_3&+&\nonumber\\
     +1/2 *\int\cdot\int \left  (\pm A_1(x_1)A_2(x_2)
     A_3(x_3)\right )_{with \;  A_1(x_1)\leftrightarrow A_2(x_2) \; and \; -\; for \; anticyclic}
     dx_1dx_2dx_3.\nonumber
   \end{eqnarray}
   Here of coursee $A_1(x_1) \leftrightarrow A_2(x_2)$ means that the two
   symbols $A_1(x_1)$ and $A_2(x_)$ are permuted relative to the original
   writting order.
   But it is important, because we in this way get an anticyclic ordering made
   into a cyclic one and opposite. The idea should be, that we can in this way
   reach anticyclic orderings and thus get an integral over the whole
   cartesian product of three full manifold factors.

   Out of the a priori integral with three factors which were only extended
   over the configurations in cyclic ordering (\ref{restrict3}) we mannaged
   to get two different integrals over the whole space of configurations
   of three points
   \begin{eqnarray}
    B&=& 1/2 * \int\cdot\int \left(A_1(x_1)A_2(x_2)
     A_3(x_3) \right)_{with A_1(x_1) \leftrightarrow A_2(x_2)\; for \, anticyclic}
     dx_1dx_2dx_3\\
   F&=& 1/2 *\int\cdot\int \left  (\pm A_1(x_1)A_2(x_2)
     A_3(x_3)\right )_{with \;  A_1(x_1)\leftrightarrow A_2(x_2) \; and \; -\; for \; anticyclic}
     dx_1dx_2dx_3.\nonumber
   \end{eqnarray}
   The meaning of ``for anticyclic'' in the lower indices asigned to the
   products in the integrands is, that when the three arguments
   $x_1,x_2, \, and \, x_3$ taken in the order of the writting are placed
   anti-cyclically on the circle, we shall make the permutation suggested
   and for the $F$ expression also a sign change. This will bring the arguments
   always to be in the cyclic order and thus reachable from the same
   configuration by an orientation preserving diffeomorphism. Thus it becomes
   needed to have the whole integral $B$ or $F$ in the action, if it shall
   be just diffeomorphism symmetric under the orientation preserving
   diffeomorphisms.

   The spirit in which we want to read the above is that we consider
   the fields going into $B$ as normally being different fields than
   those in $F$, although we should in principle have a chanse of finding
   the same original field again in both types of integrals. But in practise
   - especially if there are in the fundamental theory of physics
   much more fields, than we have discovered - we may ignore such relations
   and think of the fields in $B$ and in $F$ different kinds.

   We see that if we permute the writting order of the fields in the
   expression $F$ by an odd permutation we get from cyclic to anti-cyclic
   order of the arguments relative to the order of writting, and thus are
   enforced to switch the sign according to the index on the product.

   This means that we have mannaged to formally make these fields in the
   $F$ type expession to become fermion fields. Similarly the fields
   in the expression $B$ are still commuting and are analogous to boson fields.

   However, the reader should notice, that we have no need so far for
   introducing quantum mechanics. We just work with diffeoorphism
   symmetry under orientation preserving or non-preserving diffeomorphisms
   and fields that could be classicaal or quantum as you may like. So no
   quantum mechanics is needed in spite of that we mannage to get fermions.
   It was just by a formal trick.
   
  {\bf Resume: Old: diffeomorphism symmetry $\Rightarrow$ locality. New: Only
    orientation preserving diffeomorphisms symmetry $\Rightarrow$ locality with
    fermions.}

  \begin{itemize}
  \item Assumming invariance (of the action) under both orientation
    preserving and orientation inverting diffeomorphisms we showed
    several years ago, that one gets {\bf practically} locality, (Thinking
    of as a function of ordinary (commuting) fields $\phi(x)$.)

  \item In todays work: Assuming only symmetry of the action under the
    orientation preserving diffeomorphisms, we need to introduce products
    of fields defined on an ordered set of points specifying an orientation.
    Contributions antisymmetric in the orientation may be written in a way
    looking formally anticommuting.
    \end{itemize}

  {\bf What we think of as ``locality''.}

  By {\bf ``locality''} we here think of the action being of the form of a
  space time intergal
  \begin{eqnarray}
    ``Action''[\phi] &=& \int {\bf \cal L}(\phi(x),
    \partial_{\mu}\phi(x),... )d^4x. \label{l}
    \end{eqnarray}
  This form of the action is a crucial ingredient in obtaining locality in the
  sense that there is no immediate influence going on over space-like distances.
  However, we did {\em not} get this form out of our diffeomorphism
  symmetry but only the more general form (\ref{eq1}) of the action being
  a (presumably complicated) function of a lot of integrals of this form
  (\ref{l}). Then when one looks for the equation of motion of the
  more complicated form, it comes to look as if it were derived from the
  truly local (\ref{l}) provided one can interpret the expansion coefficients,
  which are derivatives of the function as coupling constants, and in practical
  use just fit them. But it should be stressed, that in principle, if we could
  somehow guess something about the action, we might see the influence of the
  history of the universe, including both past and future, on the
  {\em coupling constants and other coefficients in the Lagrangian}.
  For instance you could imagine, that the cosmological constant (one of the
  coefficients) is influenced from the development of the universe, and in
  that way somehow get adjusted to its extremely low value. That might be esier
  to accept\cite{Brioni} in our model with the cosmological constant feeling
  even the future.

  {\bf Only did dimension $d=1$:}
  
  We only fully understand the fermions comming in in the $d=1$ dimensional
  case, because we in this case do not need any surfaces to help the ordered
  set of $d+2$ points to specify an orientation.

  
  {\bf Random Dynamics Spirit}
  We hope that the present idea for getting fermions come out almost as a
  nessecity could be built into some speculative random dynamics model, such
  as what Astri Kleppe and I are working on presently, a model with a graph
  taken as the fundamental physics. This would be a very special and
  almost certainly wrong guess, but it can be justified in the spirit
  that if we make long calculations and exapnsions in some limits on it,
  it might in the sprit of Random Dynamics not matter where we start - it
  is the expansions and limits causing approximations to the start that
  matters - and thus e.g. a graph could be o.k..

  Hope that almost any speculative model should give the right theory in the
  limits in which we see it.

  Good excuse for e.g. a graph model:

  we do not have to believe really
  that universe was a graph, but just hope that our model does not matter so
  much, so also a graph would be o.k.. 

  {\bf A figure that could be interpreted as a graph. Lobachevski plane. }
\begin{figure}
  \includegraphics[scale=0.10]{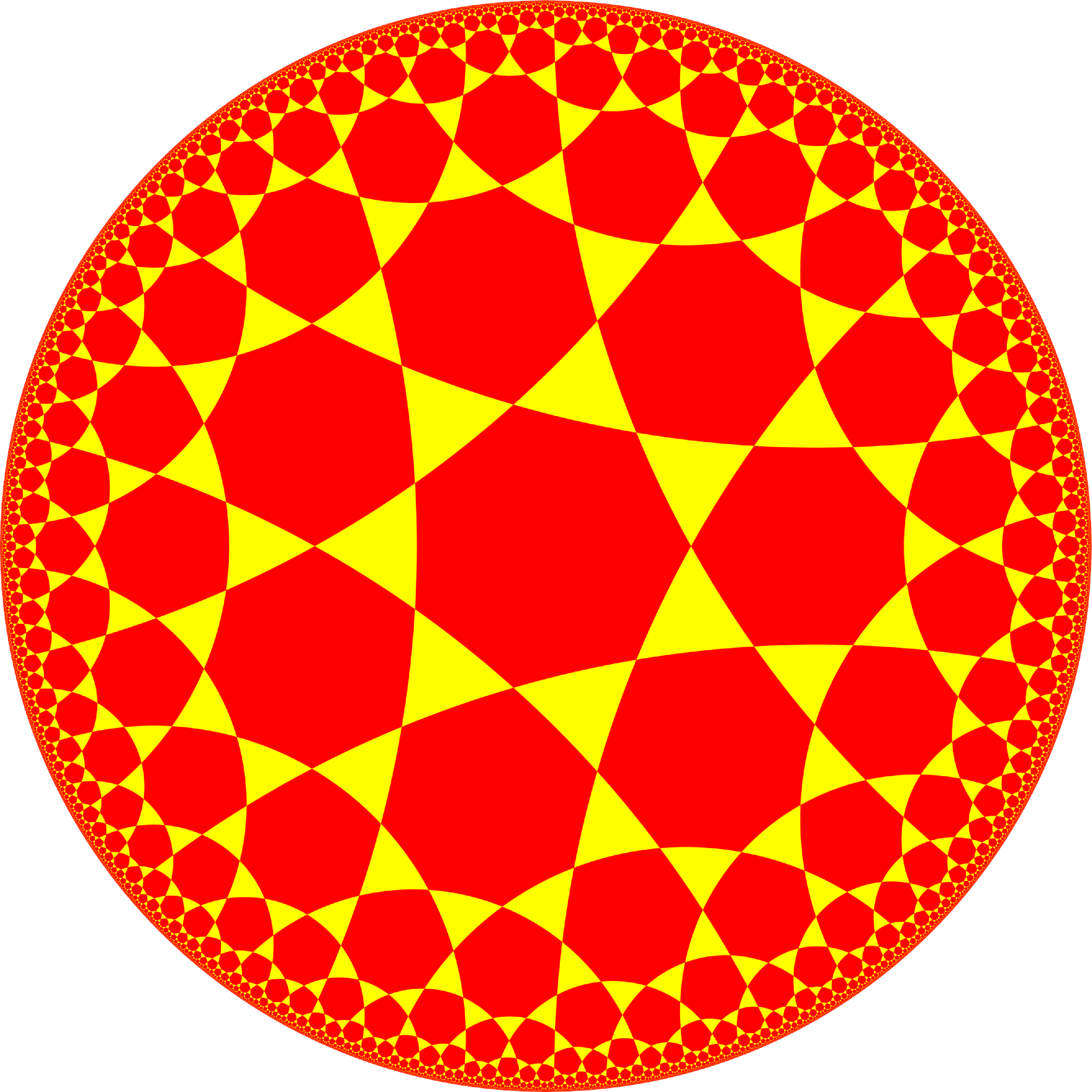}
  \caption{ We have as an example here drawn a figure that could be a planar
    graph, or just some structure filling a plane and being symmetric as
    the Lobachevski plane. The border line curve could be modelled to represent
    the space-time. In the simplified case of getting this borderline only
    one-dimensional it would be only the time, say. If we could arrange some
    looseness in this structure we might relatively easy get it aquire
    diffeomorphism symmetry. This just to tell that making speculative very
    general structures give us some manifold is not so hopeless. }
  \end{figure}

  \section{Conclusion}
  \label{conclusion}

  We have developped our earlier work of arguing that the assumption
  of diffeomorphism invariance for a field theory action not a priori
  assumed to be local, but rather exceedingly general, only ``analytic''
  in the sense of being Taylor series exapndable, restricts the  form of the
  action to be so that it effectively would be conceived of as the usually
  assumed forn (\ref{eq2}) which is basic behind the principle of
  locality. Our development consisted in {\bf not assuming diffeomorphism
    symmetry under all diffeomorphisms, but only under orientation preserving
    ones.}  We showed that this development - really weakening the main
  assumption to only orientable diffeomorphisms - lead to the appearance
  of classical fields with anti-commutation properties, supposedly sufficient
  for playing the role of fermions in the theory appearing. It should be
  stressed that we do not consider a quantum theory, but rather only classical
  fields, so the appearance of ``fermions'' is rather remarkable in this light.

  Indeed our argumentation goes by having to introduce symmetrized and
  antisymmetrized products of fields in order to from the model with only
  orientable diffeomorphism symmetry produce a formalism with formally
  diffeomorphism symmetry under all diffeomorphisms, also the orientation
  shifting ones. It is then these anti-symmetrized products, which we
  want to interpret as givng us the fermion fields. The point is that an
  orientation is represented by an {\bf ordered} set of points in space-time.
  Then the idea was so to speak to identify the ordering of the points
  in the specification of the orientation with the ordering in the
  product writting.

\section*{Acknowledgement}
I thank the Niels Bohr Institute for status as emeritus and Astri
Kleppe for collaboration of many of the ideas leading up to the present
work. It is also the hope that the above idea might find its way
into the work presently going on with Astri Kleppe.

\end{document}